\documentclass[aps,
	prf,
	superscriptaddress,
	reprint,
	onecolumn,
	amsfonts,
	amssymb,
	amsmath,
]{revtex4-2}

\usepackage{graphicx}
\usepackage{xcolor}

\newcommand{\p}{\partial}
\newcommand{\derp}[2]{\dfrac{\p #1}{\p #2}}

\newcommand{\R}{\mathcal{R}}

\newcommand{\Votk}{V_{\kk12}}
\newcommand{\Rotk}{\R_{12}^{\kk}}
\newcommand{\Rkto}{\R_{\kk2}^{1}}
\newcommand{\Rkot}{\R_{\kk1}^{2}}

\newcommand{\kk}{\boldsymbol{k}}

\newcommand{\nk}{n_{\kk}}
\newcommand{\Stk}{St_{\kk}}
\newcommand{\fk}{\mathcal{F}_{\kk}}
\newcommand{\dk}{\mathcal{D}_{\kk}}

\newcommand{\diff}{\mathrm{d}}

\newcommand{\phik}{\phi_{\kk}}
\newcommand{\ok}{\omega_{\kk}}
\newcommand{\xik}{\xi_{\kk}}

\newcommand{\oo}{\omega_{1}}
\newcommand{\ot}{\omega_{2}}

\newcommand{\khmin}{k_{h{\rm ,min}}}
\newcommand{\kzmin}{k_{z{\rm ,min}}}

\newcommand{\khmax}{k_{h{\rm ,max}}}
\newcommand{\kzmax}{k_{z{\rm ,max}}}

\newcommand{\kdinf}{k_{d,{\rm inf}}}
\newcommand{\kdsup}{k_{d,{\rm sup}}}

\newcommand{\kf}{k_{\rm f}}
\newcommand{\kfh}{k_{{\rm f} h}}
\newcommand{\kfz}{k_{{\rm f} z}}
\newcommand{\of}{\omega_{\rm f}}
\newcommand{\xif}{\xi_{\rm f}}

\newcommand{\tnl}{\tau_{\rm nl}}
\newcommand{\rB}{r_{\rm B}}

\newcommand{\bnabla}{\boldsymbol{\nabla}}
\newcommand{\sign}{{\rm sign}}

\begin{document}

\title{Non-local evolution in forced internal gravity wave turbulence}

\author{Vincent Labarre}
\email[]{vincent.labarre@univ-amu.fr}
\affiliation{Aix-Marseille Univ., CNRS, Centrale Méditerranée, IRPHE, F-13013 Marseille, France}
\affiliation{Universit\'{e} C\^{o}te d'Azur, Observatoire de la C\^{o}te d'Azur, CNRS, Laboratoire Lagrange, Nice, France.}

\author{Giorgio Krstulovic}
\email[]{giorgio.krstulovic@oca.eu}
\affiliation{Universit\'{e} C\^{o}te d'Azur, CNRS, Institut de Physique de Nice - INPHYNI, Nice, France}
\affiliation{Universit\'{e} C\^{o}te d'Azur, Observatoire de la C\^{o}te d'Azur, CNRS, Laboratoire Lagrange, Nice, France.}

\author{Sergey Nazarenko}
\email[]{sergey.nazarenko@unice.fr}
\affiliation{Universit\'{e} C\^{o}te d'Azur, CNRS, Institut de Physique de Nice - INPHYNI, Nice, France}

\begin{abstract}
	We investigate Weak Internal Gravity Wave Turbulence by performing forced-dissipated simulations of the Wave Kinetic Equation in the hydrostatic limit. We vary the position of the forcing, allowing us to investigate dynamical properties and scaling associated with the different non-local interactions, namely Parametric Sub-Harmonic-Instability, Induced-Diffusion, and Elastic-Scattering. Whatever the position of the forcing, there is an accumulation of energy at large horizontal scales, characteristic of stratified turbulence, and a steady energy spectrum roughly following the scaling $\propto k_h^{-1.69}$ at all horizontal scales, $k_h$ being the horizontal wave-vector. However, our simulations show that the temporal evolution depends on the relative position of the forcing with respect to dissipation, and that different scaling laws are observed for large vertical wave-vectors and small vertical wave-vectors. This study also clarifies the different scaling laws that can be obtained by considering only Induced-Diffusion interactions.
\end{abstract}

\maketitle

\section{Introduction \label{sec:Introduction}}

Internal Gravity Waves (IGW) propagate in the bulk of stratified fluids, which are ubiquitous in astrophysical and geophysical flows \cite{vallis2017atmospheric}. They can interact together, as with vortical and shear modes of the flow, leading to a very complex dynamics \cite{bartello1995geostrophic,herbert2016waves,pouquet2017dual,caulfield2021layering,cox2023inertia, cocciaglia2025long}. Nonlinear internal wave interactions transfer energy among scales, to smaller and larger scales than the forced scales. The study of these transfers is particularly difficult for three main reasons: i) In strongly stratified turbulent flows of interest (ocean, atmosphere, star cores), there is a huge range of spatial and temporal scales that is impossible to reach by brute force direct numerical simulations \cite{laval2003forced,waite2006stratified,brethouwer2007scaling,augier2015stratified,howland2021quantifying,labarre2024internal,alexakis2024large} or experiments\cite{brouzet2016energy,rodda2022experimental,cortet2024turbulence,lanchon2025laboratory}; ii) The energy transfers are anisotropic; iii) They can occurs between waves having similar wave-vectors and frequencies (local interactions), and waves with very different wave-vectors and frequencies (nonlocal interactions). Quantifying the energy transfers is not only an interesting problem. Internal waves transfer energy to small scales that are not explicitly resolved in, e.g., oceanic models \cite{stevens2013what}. Therefore, quantifying fluxes carried by internal waves is of paramount importance for inferring the small-scale mixing and then predicting the ocean's large-scale dynamics \cite{polzin2014finescale,mackinnon2017climate,dematteis2024interacting}. \\

The Weak Wave Turbulence Theory (WWT) describes weakly nonlinear waves such as internal waves in strongly stratified flows \cite{zakharov1992kolmogorov,nazarenko2011wave,galtier2022physics}. The theory was developed to
describe the kinetics of phonons in anharmonic crystals \cite{peierls1929kinetischen}, and then by \cite{hasselmann1966feynman} for fluid dynamics. Since then, the WWT has been applied to internal waves \cite{olbers1976nonlinear}, with different methods and simplifications; see \cite{lvov2012resonant} for reviews. The theory provides a wave kinetic equation (WKE), which describes the evolution of the wave energy spectrum over very long time scales. For strongly anisotropic waves, the WKE becomes a bi-homogenous function of the vertical and horizontal wave numbers, motivating to seek for pure anisotropic power-law non-equilibirum steady solutions, associated with a constant flux and ruled by local interactions \cite{zakharov1992kolmogorov,nazarenko2011wave,galtier2022physics,pelinovsky1977weak,caillol2000kinetic,lvov2001hamiltonian}. However, all such theoretical predictions turned out to mathematically ill-defined, and therefore, physically irrelevant for IGW \cite{caillol2000kinetic,lvov2010oceanic}. Later, after a detailed analysis of the WKE, a new steady solution was found numerically \cite{lvov2010oceanic}. Yet, for this solution, any deviation of the exponents in this power-law spectrum leads to a divergence of the collision integral, making the physical realizability of the spectrum unclear. Finally, by considering only one class of non-local interactions called Induced Diffusion, another steady-state solution was found through a diffusion approximation \cite{lanchon2023energy}. Finally, note that a steady-state solution outside the hydrostatic limit exists, but is so far limited to 2-dimensional IGW \cite{shavit2025turbulent}. \\

Several studies have focused on the energy transfers of IGW \cite{dematteis2021downscale,wu2023energy,dematteis2024interacting,wu2025induced,eden2019numerical,olbers2020psi} for a given energy spectrum (i.e., for one time step). Other recent studies investigated the evolution of the wave energy spectrum under the effect of wave-wave and wave-slow modes interactions for decaying simulations \cite{scott2024evolution,scott2025evolution}, evidencing the complex dynamics of internal waves when both stratification and rotation are present. All these difficulties pushed us to study the dynamics of pure internal gravity waves (no rotation) in the hydrostatic limit under forcing and dissipation \cite{labarre2025wave}.
Consistent with earlier studies, our previous study confirmed that both local and non-local interactions are important in the IGW dynamics. Particularly, the three non-local interactions identified by \cite{mccomas1977resonant}: Elastic Scattering (ES), Parametric Subharmonic Instability (PSI), and Induced Diffusion (ID). In conclusion, there is no yet a comprehensible theoretical prediction able to explain our simulation results with a small-scale forcing, challenging the WWT framework. \\

In the present study, we investigate the IGW dynamics using the same methodology as in \cite{labarre2025wave}, but with several simulations at different forced wave vectors. It allows us to address better how wave dynamics transfer energy to small and large scales. Using earlier works \cite{mccomas1977resonant,lanchon2023energy}, we also clarify theoretical predictions for IGW governed by ID interactions. The remainder of the manuscript is as follows. In section~\ref{sec:Methods}, we present the theory and numerics of the WKE and its simulation. A first subsection~\ref{subsec:WKE} describes the WKE. The second subsection~\ref{subsec:theory} recaps the theoretical predictions for the steady spectrum and presents the different predictions we can obtain for ID interactions. The third subsection~\ref{subsec:numerics} describes our numerical method for solving the forced-dissipated WKE and our five simulations. In section~\ref{sec:Results}, we analyze our simulations and compare them to the theoretical predictions. The first subsection~\ref{subsec:intermediate} presents the simulation with intermediate-scale forcing. It allows us to present the different wave interactions and draw general properties of the wave spectrum evolution. The second subsection~\ref{subsec:small-large-scale} presents simulations with small- and large-scale forcing. It allows us to investigate the properties of ID and PSI interactions. The third subsection~\ref{subsec:small-large-frequency} presents simulations with small- and large-frequency forcing. It allows us to investigate the properties of ES interactions. In the fourth subsection~\ref{subsec:comparison-ID}, we compare our simulations to the ID predictions. We give our conclusions and perspectives in section~\ref{sec:Conclusions}. We leave computational details for the derivation of the ID equation in Appendix~\ref{appendix}. \\

\section{Methods \label{sec:Methods}}

\subsection{The Wave Kinetic Equation \label{subsec:WKE}}

Starting from the Boussinesq equations for a linearly stratified fluid, and considering only weakly nonlinear waves in an infinite periodic domain, one can derive the WKE for the wave energy spectrum on long time scales \cite{zakharov1992kolmogorov,nazarenko2011wave,galtier2022physics}. We here use the hydrostatic limit and the WKE derived by \citet{lvov2001hamiltonian}:
\begin{align}
    \label{eq:WKE}
	\dot{n}_{\kk} &= St_{\kk} = \int ~ \left[ \Rotk - \Rkto - \Rkot \right] ~ \diff^3 \kk_1 \diff^3 \kk_2 \\
	\Rotk &= 4 \pi ~ |\Votk|^2 ~ \left( n_1 n_2 - n_{\kk} n_1 - n_{\kk} n_2 \right) ~ \delta(\kk-\kk_1-\kk_2) ~ \delta(\ok-\oo-\ot) \\
	\Votk &= \sqrt{\frac{k_h k_{1h} k_{2h}}{32}} \left( \frac{\kk_h \cdot \kk_{1h}}{k_h k_{1h}} \sqrt{\left|\frac{k_{2z}}{k_z k_{1z}}\right|} + \frac{\kk_h \cdot \kk_{2h}}{k_h k_{2h}} \sqrt{\left|\frac{k_{1z}}{k_z k_{2z}}\right|} + \frac{\kk_{1h} \cdot \kk_{2h}}{k_{1h} k_{2h}} \sqrt{\left|\frac{k_z}{k_{1z} k_{2z}}\right|} \right)
\end{align}
where $\nk$ is the 3D wave-action spectrum, $\kk$ are the wave-vector, $k_h$ their horizontal projection, $k_z$ their vertical (along stratification) projection, $\ok = N k_h /|k_z|$ is the wave frequency with $N$ the buoyancy (Brunt-Väisälä) frequency, $\Votk$ is the interaction coefficient, and $\Stk$ is the collision integral that accounts for wave-wave interactions. Waves interact only if their corresponding wave-vectors lie on the resonant manifold defined by the equations
\begin{eqnarray}
	\kk = \kk_1 + \kk_2 ~~~~ \text{and} ~~~~ \ok = \oo + \ot \label{eq:resManifold},
\end{eqnarray}
or respective equations with cyclic permutation of indices. We consider axisymmetric and vertically symmetric spectra, i.e., depending only on $(k_h,|k_z|)$. The 2D wave energy spectrum is then defined as
\begin{equation}
	e(k_h,k_z,t) = 4 \pi k_h \ok \nk,
\end{equation}
such that the total energy per unit of volume is $E(t)=\int_{0}^\infty \int_{0}^\infty e(k_h,k_z,t)\diff k_h \diff k_z$. \\

Importantly, once we take the hydrostatic limit, the dynamics become bihomogeneous. What matters then is the wave vector's relative position with respect to the forcing and dissipation, not the absolute values of $k_h$, $k_z$, or the frequency.

\subsection{Theoretical predictions \label{subsec:theory}}

It is natural to look for steady solutions of the WKE ($\dot{n}_{\kk}=St_{\kk}=0$) of the form $\nk \propto k_h^{\nu_h} |k_z|^{\nu_z}$ or, equivalently,
\begin{equation}
	\label{eq:energyscalings}
	e(k_h,k_z) \propto k_h^{\nu_h + 2}|k_z|^{\nu_z - 1}, ~~~~ e(\ok,k_z) \propto \ok^{\nu_h + 2}|k_z|^{\nu_h + \nu_z + 2}, ~~~~ e(\xik,k_z) \propto \xik^{\nu_h + 2}|k_z|^{2\nu_h + \nu_z +5},
\end{equation}
for the energy spectrum, where $\xik=k_h/k_z^2$ is an important quantity for ID triads \cite{lanchon2023energy}. Several theoretical predictions have been obtained in the literature, corresponding to particular values of $(\nu_h,\nu_z)$. Perhaps the simplest to obtain is the thermal equilibrium - Rayleigh-Jeans spectrum, which corresponds to $\nk \ok \propto 1$, i.e., $(\nu_h,\nu_z)=(-1,1)$. Physically, this spectrum corresponds to the equipartition of energy among waves. Assuming that local interactions are dominant, standard WWT tools allow us to find a non-equilibrium Kolmogorov-Zakharov spectrum $(\nu_h,\nu_z)=(-7/2,-1/2)$ \cite{pelinovsky1977weak,caillol2000kinetic,lvov2001hamiltonian}. This spectrum corresponds to a constant energy flux through scales. However, the Kolmogorov-Zakharov spectrum was shwon be non-local, i.e. it leads to divergences in the collision integral. Such divergences make this spectrum no realisable and therfore completely spurious. \cite{nazarenko2011wave}. These spectra are therefore not physically relevant. A rigorous study of the collision integral convergence showed that the collision integral converges only on the segment $(\nu_h\in[-4,-3],\nu_z=0)$ \cite{lvov2010oceanic,dematteis2021downscale}. The numerical integration of the collision integral finally leads to a single steady state prediction $(\nu_h,\nu_z)\simeq(-3.69,0)$. Yet, the stability of this spectrum remains unclear since any deviation of the exponent $\nu_z$ would lead to a divergent collision integral. Finally, based on the idea that nonlocal ID interactions are dominant, one can approximate the collision integral by a non-linear diffusion process \cite{mccomas1977resonant}, and find a steady state prediction for it $(\nu_h,\nu_z)=(-3,-1)$ \cite{lanchon2023energy}. Note that all these theoretical predictions give a single scaling for all scales. As we explain below, it is in disagreement with our WKE simulations, which show different scaling at small and large scales. We summarize all the theoretical predictions in table.~\ref {tab:predictions}. \\

\begin{table}
	\begin{tabular}{| c | c | c | c | c |} 
		\hline
		{\bf Prediction} & {\bf Scaling} $\nk$ & {\bf Description} & {\bf Problems} & {\bf References} \\ 
		\hline
		Rayleigh-Jeans & $k_h^{-1} |k_z|^1$ & Equipartition of energy & Divergence (non-local) & \cite{pelinovsky1977weak,caillol2000kinetic,lvov2001hamiltonian} \\ 
		\hline
		Kolmogorov-Zakharov & $k_h^{-7/2} |k_z|^{-1/2}$ & Energy flux across scales & Divergence (non-local) & \cite{pelinovsky1977weak,caillol2000kinetic,lvov2001hamiltonian} \\
		\hline
		Numerical solution & $k_h^{-3.69} |k_z|^0$ & Convergent collision integral & Divergent flux & \cite{lvov2010oceanic,dematteis2021downscale}\\
		\hline
		Induced Diffusion & $k_h^{-3} |k_z|^{-1}$ & ID triads only, power law at large scales & No other interaction & \cite{lanchon2023energy} \\
		\hline
		Induced Diffusion & $k_h^{-6} |k_z|^5$ & ID triads only, peaked spectra at large scales & No other interaction & This study \\
		\hline
	\end{tabular}
	\caption{List of theoretical predictions for IGW turbulence in the hydrostatic limit. The scaling laws are given for the 3D wave-action spectrum $\nk \propto k_h^{\nu_h} k_z^{\nu_z}$, but are easily translated in terms of energy spectrum using (\ref{eq:energyscalings}). \label{tab:predictions}}
\end{table}

\begin{figure}
	\centering
	\includegraphics[width=0.8\columnwidth]{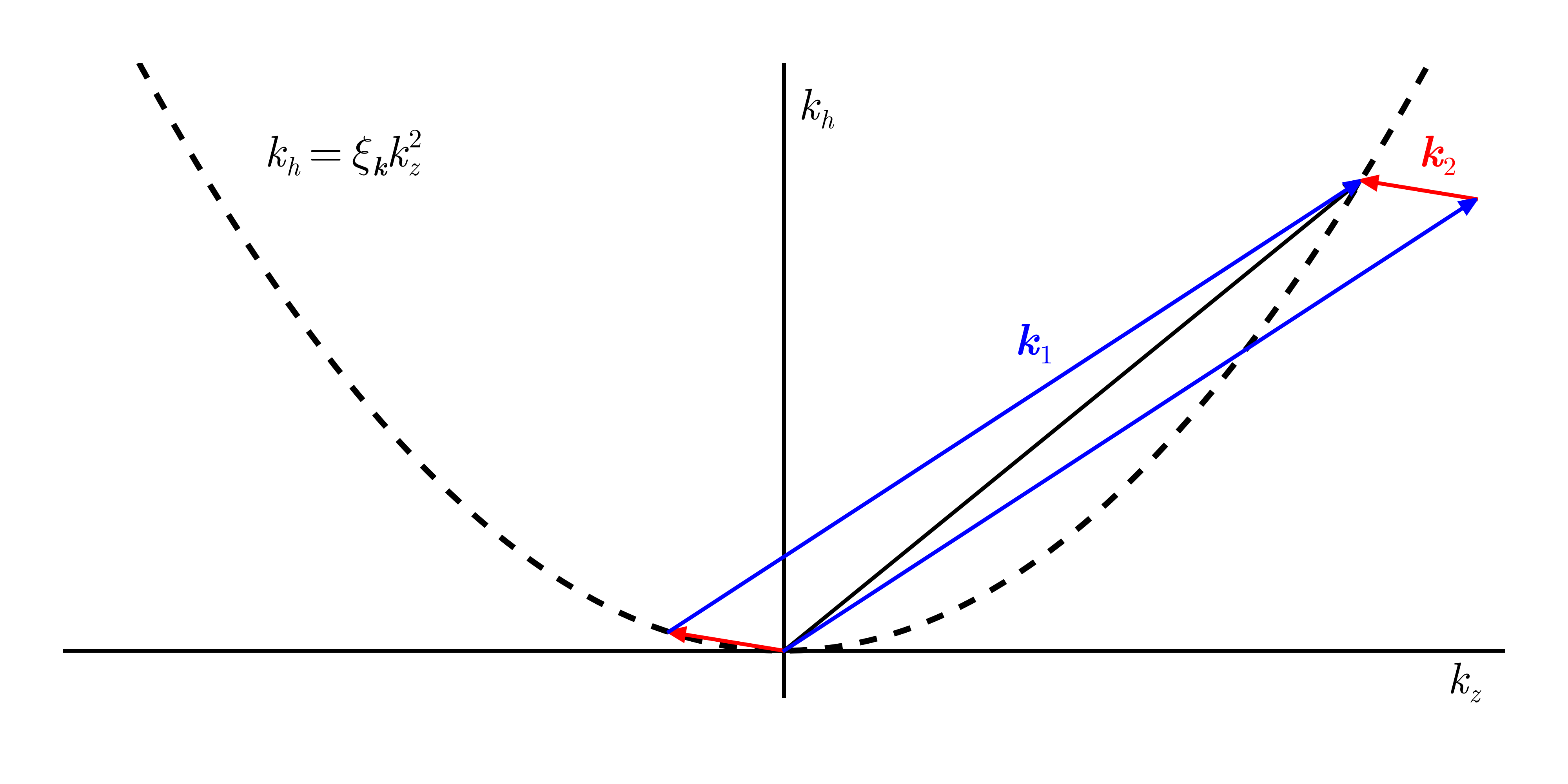}
	\caption{Illustration of an ID triad with $\kk=\kk_1+\kk_2$. We represent the curve $k_h = \xik k_z^2$ with a dashed line. For ID interactions, both $\kk$ and $\kk_2$ lie on this curve, with $|\kk_2|\ll|\kk|$. As a consequence, we see that $\kk_1$, does not lie on the same curve.}\label{fig1}
\end{figure}

We now present two predictions that we can obtain by considering only ID triads. To this end, we use the diffusion equation derived in \cite{mccomas1977resonant,lanchon2023energy}, which we re-derive in Appendix~\ref{appendix} with our notations for completeness:
\begin{align}
	\label{eq:DiffusionEquation}
	\derp{n}{t} &\simeq \frac{\pi^2}{2N} \left[ \frac{3}{4} \frac{1}{k_h} \derp{}{k_h} \left( k_h D_h \derp{n}{k_h} \right) + \derp{}{k_z} \left( D_z \derp{n}{k_z} \right) \right], \\
	D_h &= \int ~ k_{2h}^2 n_2 \frac{k_h^2 k_{2h}^2}{|k_{2z}|} ~ \delta\left( k_{2z} \left[ \frac{k_{2h}}{k_{2z}^2} - \frac{k_h}{k_z^2} \right] \right) ~ \diff k_{2h} \diff k_{2z}, \\
	\label{eq:DiffusionEquationEnd}
	D_z &= \int ~ k_{2z}^2 n_2 \frac{k_h^2 k_{2h}^2}{|k_{2z}|} ~ \delta\left( k_{2z} \left[ \frac{k_{2h}}{k_{2z}^2} - \frac{k_h}{k_z^2} \right] \right) ~ \diff k_{2h} \diff k_{2z},
\end{align}
with $D_h$ and $D_z$ the horizontal and vertical diffusion coefficients. We see that the resonance condition imposes $\xik = k_h/k_z^2 = \xi_2$, as noted in \cite{lanchon2023energy}. Yet, it is important to note that we do not have $\xi_1=\xik$, as shown in FIG.\ref{fig1}. Indeed, since $|k_{2z}|\gg k_{2h}$, $\kk_1$ is shifted from $\kk$ by a line almost parallel to the $k_z$ axis. Consequently, $\kk_1$ is not on the $k_{1h}=\xik k_{1z}^2$ curve, whose slope is finite and equal to $\derp{k_h}{k_z}=2\xik k_z$. It follows that the diffusion proceeds in the 2D space, and not only on a $\xik=\text{constant}$ line. It is different from Rossby waves, for which the diffusion occurs only on the specific line $\ok=\of$ of the spectral space \cite{balk1990nonlocal,connaughton2010nonlocal,nazarenko2011wave}. 

We can simplify $D_h$ and $D_z$ further by integrating over $k_{2h}$. It follows that
\begin{align}
	\label{eq:Dh}
	D_h &= k_h^6 k_z^{-8} ~ \int ~ k_{2z}^8  n(\xik k_{2z}^2,k_{2z},t) ~ \diff k_{2z}, \\
	\label{eq:Dz}
	D_z &= k_h^4 k_z^{-4} ~ \int ~ k_{2z}^6  n(\xik k_{2z}^2,k_{2z},t) ~ \diff k_{2z}.
\end{align}
In all cases, we consider that the steady solution is bi-homogeneous $\nk \propto k_h^{\nu_h} |k_z|^{\nu_z}$, and such that the two terms on the right-hand side of the diffusion equation \eqref{eq:DiffusionEquation} both equal zero. It occurs when both the horizontal and vertical wave-action fluxes,
\begin{equation}
	P_h = - \frac{3\pi^3}{4N} k_h D_h \derp{n}{k_h} ~~~~ \text{and} ~~~~ P_z = - \frac{\pi^3}{N} k_h D_z \derp{n}{k_z},
\end{equation}
are independent of $k_h$ and $k_z$ respectively. Note that, with these definitions, the diffusion equation reads $2\pi k_h \derp{n}{t} = - \derp{P_h}{k_h} - \derp{P_z}{k_z}$. From here we can derive two steady-state solutions, depending on the approximations we use to compute the diffusion coefficients. Importantly, 
\begin{equation}
    \label{eq:fluxdirection}
	\sign \, P_h = - \sign \, \derp{n}{k_h} = - \sign \, \nu_h ~~~~ \text{and} ~~~~ \sign \, P_z = - \sign \, \derp{n}{k_z} = - \sign \, \nu_z
\end{equation}
so we have direct wave-action transfers for $\nu_h,\nu_z < 0$ and inverse wave-action tranfers for for $\nu_h,\nu_z > 0$. \\

The first prediction is derived by \citet{lanchon2023energy}. They assume that the integrals in the diffusion coefficients are over large scales only, and that the steady-state scaling is valid at large scales, so we replace $n_2 \propto k_{2h}^{\nu_h} |k_{2z}|^{\nu_z}$ in the integrals (\ref{eq:Dh}-\ref{eq:Dz}). Doing so, they obtained $D_h \propto k_h^{\nu_h+6} |k_z|^{-2\nu_h+\nu_z-8}$ and $D_z \propto k_h^{4+\nu_h} |k_z|^{-4-2\nu_h}$ such that the constant fluxes conditions lead to $(\nu_h,\nu_z)=(-3,-1)$. Note that this derivation assumes that power-law scaling holds near the forcing region, which conflicts with the non-locality assumption. Indeed, substituting this spectrum into the original collision integral gives divergence at large wavenumbers, i.e. nonlocal interactions with the UV region and not the IR scales, as we assumed in our derivation. In fact, the spectrum near the forcing scale should not be universal as it strongly depends on the details of the forcing mechanism. However, despite this apparent inconsistency, the prediction agrees well with our numerical simulations of the WKE, as we show later. \\

The other prediction follows from assuming that the spectrum is very peaked around the forcing region, with an effective cutoff, such that the interactions with the forcing are dominant so the integrals in the diffusion coefficients are treated as constants. Indeed, in the integrals \eqref{eq:Dh} and \eqref{eq:Dz}  defining the diffusion coefficients $k_{2h} =\xi_k k^2_{2z} \ll k_{2z}$, see Fig.\ref{fig1}, so, unless the $k_h$-derivative of the spectrum is very strong at the forcing scale, one can take $n(\xi_k k^2_{2z} , k_{2z}) \approx n(0, k_{2z})$, and the $k$-dependence of the integrals disappears. Within this approximation, $D_h \propto k_h^6 |k_z|^{-8}$ and $D_z \propto k_h^4 |k_z|^{-4}$ such that the constant-flux conditions lead to $(\nu_h,\nu_z)=(-6,5)$, namely
\begin{equation}
	\label{eq:IDnewprediction}
	\nk \propto k_h^{-6} |k_z|^5.
\end{equation}
Although this prediction is more justified, in the sense that it satisfies scale separation between the forcing and the inertial range where the scaling law is valid, we  observe only a partial agreement with our simulations of the WKE. It is easy to see that we also have three scaling solutions more in which one of the flux components, or both, are zero, $(\nu_h,\nu_z)=(-6,0)$, $(\nu_h,\nu_z)=(0,5)$ and $(\nu_h,\nu_z)=(0,0)$.

\subsection{Forced-dissipated simulations \label{subsec:numerics}}

We perform numerical simulations of the forced-dissipated WKE, namely
\begin{equation}
	\dot{n}_{\kk} = St_{\kk} + \fk - \dk \nk,
\end{equation} 
where $\fk$ is a forcing term and $\dk$ a dissipation coefficient. We force in a localized region of the spectral space by fixing
\begin{equation}
	\label{eq:fk}
	\fk = \frac{f_0}{\ok} \exp\left[ - \frac{\left(\ln k_h - \ln\kfh \right)^2 + \left(\ln |k_z| - \ln|\kfh| \right)^2}{\left(\ln\Delta\kf\right)^2} \right]
\end{equation}
were $(\kfh,|\kfz|)$ are the wave vectors component amplitudes of the forced modes, $\Delta\kf$ fixes the width of the forcing, and the normalization factor $f_0$ is fixed such that the energy injection rate $P=4\pi\int_{0}^\infty \int_{0}^\infty \ok \fk k_h \diff k_h \diff k_z$, computed numerically, is equal to unity. The dissipation coefficient is fixed to
\begin{equation}
	\label{eq:dk}
	\dk = \frac{1}{\ok} \left[ \left(\frac{k}{\kdsup}\right)^8 + \left(\frac{k_h}{\kdinf}\right)^{-8} + \left(\frac{|k_z|}{\kdinf}\right)^{-8} \right]
\end{equation}
such that energy is efficiently dissipated for $k_h, |k_z| \lesssim \kdinf$ and $\sqrt{k_h^2 + k_z^2} \gtrsim \kdsup$. We express time in units of the non-linear time scale $\tnl=(k_f^2 P/\of)^{-1/2}$, with $1/k_f$ being the typical forcing length scale, $\kf=\sqrt{\kfh^2+\kfz^2}$, and $\of=N\kfh/\kfz$ is the typical frequency of the forced waves. We also define $\xif=\kfh/\kfz^2$. \\

We solve the WKE with the WavKinS software \cite{krstulovic2025wavkins}. It uses a logarithmic grid of $M_h \times M_z$ points spanning the spectral domain $[\khmin;\khmax] \times [\kzmin;\kzmax]$, with $M_h=M_z=M=80$, $\khmin=\kzmin=5\times10^{-3}$, and $\khmax=\kzmax=1$ for all simulations. We fix the dissipative wave-vectors $\kdinf=\khmin$ and $\kdsup=\khmax$, close to the boundaries of the $k$-domain, to enlarge the inertial range. For each grid point, the collision integral is a 2D integral, obtained after the parametrization of the resonant manifold, and which we compute using the trapezoidal rule on the log-grid. The numerical cost is $\propto (M_h M_z)^2$ operations per time-step, which prevents us from using large resolutions. When necessary, we interpolate the spectrum using a bilinear interpolation scheme, which preserves positivity. We use the Runge-Kutta 2 method, with an adaptive time step based on the time scale of the collision integral. See the supplemental material of \cite{labarre2025wave} for more details on the numerical method. \\

In this study, we present five WKE simulations, differing by the position of the forcing $(\kfh,|\kfz|)$ with respect to our computational box: $(0.07,0.07)$: intermediate scales; $(0.0167,0.0167)$: large scales; $(0.0167,0.3)$: small frequency; $(0.3,0.0167)$: large frequency; $(0.3,0.3)$: small scales. Note that the last simulation has already been discussed in \cite{labarre2025wave}, but has been run for longer times and is now compared to simulations with other forced wave-vectors. These simulations with forcing at the corners of the spectral space allow us to visualize the dynamics of all wave interactions better, as shown in the next section. \\

\section{Results \label{sec:Results}}

\subsection{Intermediate scales forcing \label{subsec:intermediate}}

\begin{figure}
	\centering
	\includegraphics[width=\columnwidth]{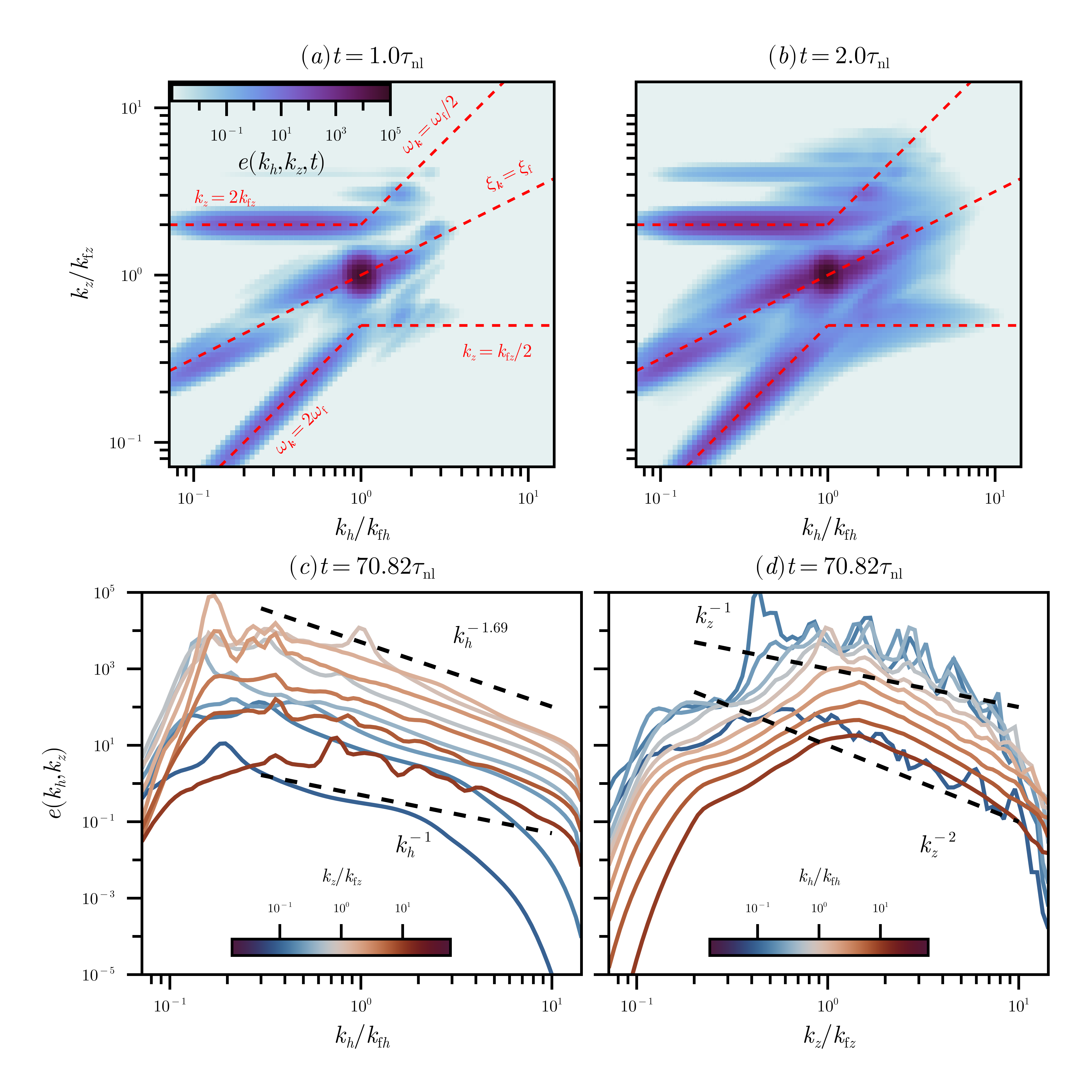}
	\caption{Energy spectrum $e(k_h,k_z,t)$ at two different times (a-b) and its slices at the last time (c-d) for the simulation with intermediate scale forcing with respect to our computational box. In panels (c-d), the dashed lines show the theoretical predictions $\propto k_h^{-1.69} k_z^{-1}$ \cite{lvov2010oceanic} and $\propto k_h^{-1} k_z^{-2}$ \cite{lanchon2023energy}.}\label{fig2}
\end{figure}

FIG.\ref{fig2}(a-b) shows two snapshots of the energy spectrum for the simulation with intermediate-scale forcing. As for other simulations, we provide a movie of the full evolution as supplemental material. In panel (a), for $t=\tnl$, we observe that energy has been transferred on six specific lines, corresponding to the different resonant interactions \eqref{eq:resManifold}; see e.g. \cite{lvov2010oceanic}. We will use the notation of \cite{dematteis2024interacting} for discussing all the interactions: UV-PSI, UV-ID, UV-ES, IR-PSI, IR-ID, IR-ES. UV (ultraviolet) interactions transfer energy to small scales while IR (infrared) interactions transfer energy to large scales. In FIG.\ref{fig2}, we plot the asymptotics of the resonances in red dashed lines. Namely, $\ok = \of/2$ for UV-PSI, $\xik = k_h/k_z^2 = \xif = \kfh/\kfz^2$ for UV-ID and IR-ID \cite{lanchon2023energy}, $k_z = \kfz/2$ for UV-ES, $\ok = 2\of$ for IR-PSI, and $k_z = 2k_z$ for IR-ES. In panel (b), for $t=2\tnl$, secondary resonances appear in the energy spectrum and local interactions smooth out the spectrum by diffusing the energy in the spectral space in an anisotropic manner. These remarks are in line with our previous study \cite{labarre2025wave}. In FIG.\ref{fig2}(c-d), we show slices of the energy spectrum in the steady state. We see that the energy spectrum does not follow the theoretical prediction $e(k_h,k_z) \propto k_h^{-1.69} k_z^{-1}$ \cite{lvov2010oceanic}, nor $e(k_h,k_z) \propto k_h^{-1} k_z^{-2}$ \cite{lanchon2023energy}. Indeed, we observe a scaling close to $k_h^{-1.69}$ for almost all $k_z$ (panel (c)). Yet, we observe two behaviors depending on $k_z/\kfz$ (panel (d)): the energy spectrum increases with $k_z$ for $k_z/\kfz<1$, while it decreases with $k_z$ for $k_z/\kfz>1$. \\

\begin{figure}
	\centering
	\includegraphics[width=\columnwidth]{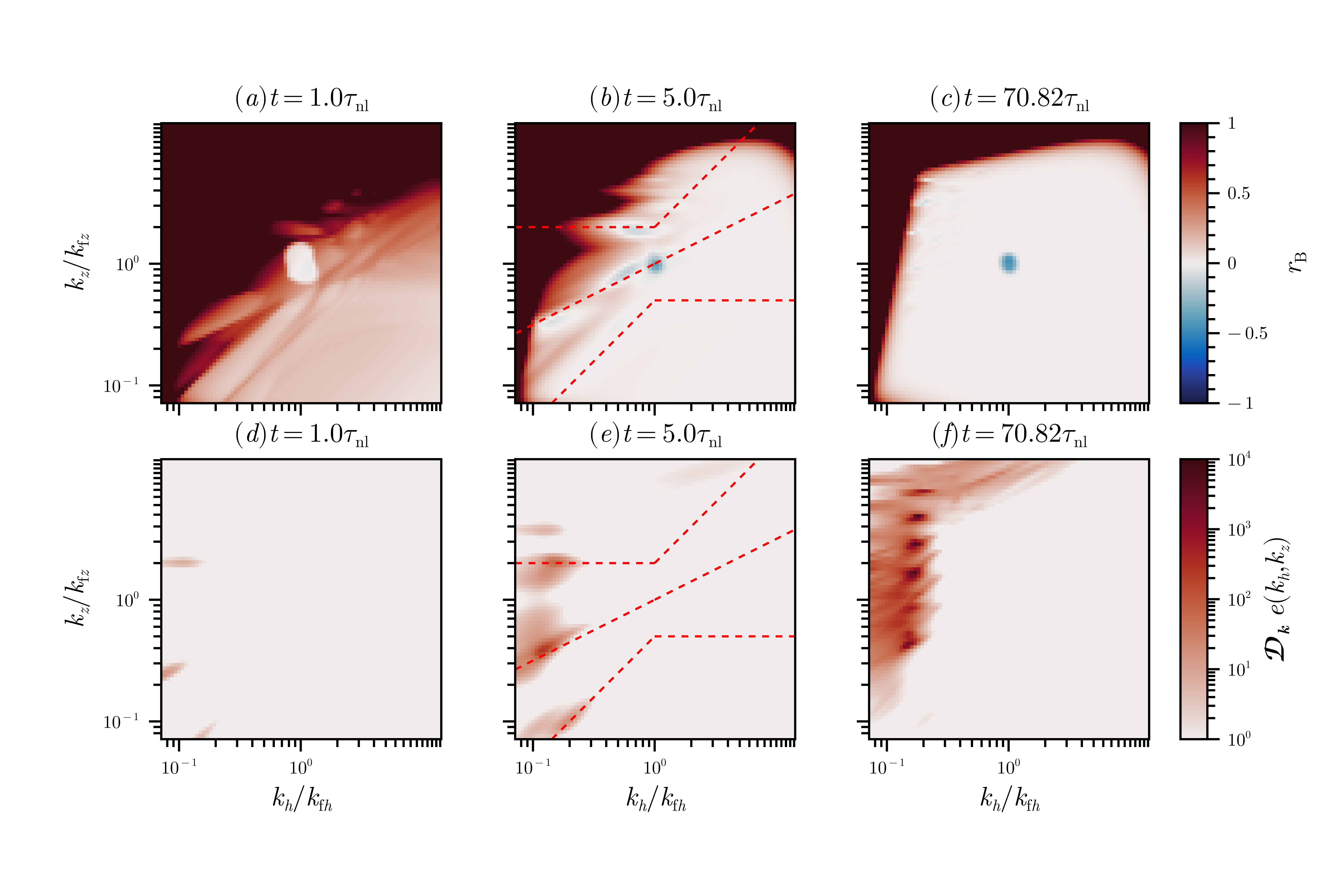}
	\caption{Boltzmann rate \eqref{eq:BoltzmannRate} (a-c) and energy dissipation rate (d-f) for the simulation with intermediate scale forcing $(\kfh,|\kfz|)=(0.07,0.07)$ at different times.}\label{fig3}
\end{figure}

In WWT, one of the main assumptions is that the nonlinear time remains significantly longer than the linear time of waves. It is usually checked by looking at the Boltzmann rate \cite{lvov2012resonant}
\begin{equation}
	\label{eq:BoltzmannRate}
	\rB = \frac{\Stk}{\ok \nk}
\end{equation} 
which is assumed to be small for weakly nonlinear interactions. Yet, in the WTT description, we can always make this ratio small or large by an arbitrary rescaling of the wave-action spectrum. Also, $\rB=0$ for a steady state, even if interactions are strongly nonlinear. Therefore, only the sign and variations of $\rB$ are relevant. In FIG.\ref{fig3}(a-c), we show the Boltzmann rate for our simulation with intermediate-scale forcing at different times. At the beginning of the simulation (panel (a)), $\rB$ is high for small frequencies and positive almost everywhere because waves receive energy through nonlinear interactions, i.e., $\Stk>0$. At about five nonlinear times (panel (b)), $\rB$ gets closer to zero at high frequencies, and we observe that forced waves transfer energy, i.e., $\Stk<0$. At the end of the simulation (panel (c)), we observe that $\rB$ is large only for large $k_z$ and/or small $k_h$ where dissipation is important, and for forced modes. At the end of the simulation, we observe a large inertial range where the Boltzmann rate approaches zero, indicating that we have reached a steady state. In FIG.\ref{fig3}(d-f), we show the dissipation rate $\dk e(k_h,k_z)$ for the same times. We observe that dissipation occurs predominantly at small frequencies, where energy accumulates at the end of the simulation. On the contrary, dissipation is negligible at large frequencies in this setup. \\

Overall, the simulation with intermediate-scale forcing shows the importance of the six branches of resonant interactions on the dynamics of internal gravity waves. Yet, our limited resolution does not allow us to investigate the behavior of the energy spectrum over a large inertial range. To isolate the influence of the interactions and to enlarge the inertial range, we ran other simulations with forcing at the four corners of the spectral space. We analyze these simulations in the next subsections. \\

\subsection{Large and small scale forcing: ID and PSI interactions \label{subsec:small-large-scale}}

\begin{figure}
	\centering
	\includegraphics[width=\columnwidth]{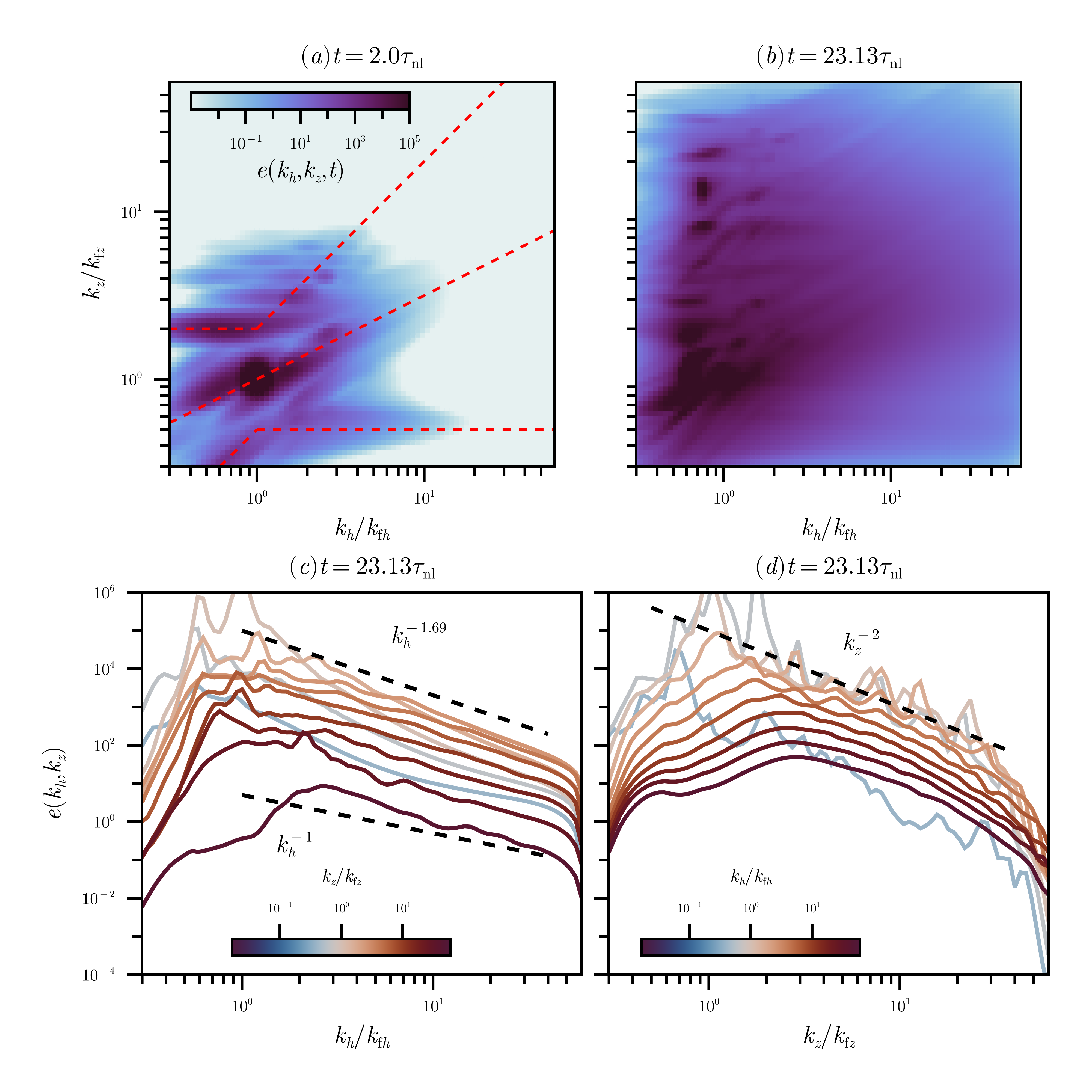}
	\caption{Energy spectrum $e(k_h,k_z,t)$ at two different times (a-b) and its slices at the last time (c-d) for the simulation with large-scale forcing with respect to our computational box. In panels (c-d), the dashed lines show the theoretical predictions $\propto k_h^{-1.69} k_z^{-1}$ \cite{lvov2010oceanic} and $\propto k_h^{-1} k_z^{-2}$ \cite{lanchon2023energy}.}\label{fig4}
\end{figure}

We show the energy spectrum of the simulation with large-scale forcing in FIG.\ref{fig4}(a-b). The interactions at play are first the UV interactions (ID, ES, and PSI), transferring energy to small scales (panel (a)). After about twenty nonlinear times, we reach a quasi-steady state (panel (b)), characterized by energy condensation at small $k_h$, with spectral peaks at various $k_z$. This condensation of energy at small wave frequencies has been noted in several studies employing direct numerical simulations of the Boussinesq equations \cite{smith2002generation,waite2011stratified,remmel2014nonlinear} or WKE \cite{scott2024evolution,labarre2025wave}. In panels (c-d), we show slices of this steady spectrum. As for the simulation with intermediate-scale forcing (FIG.\ref{fig2}(c)) and for the simulation with small-scale forcing \cite{labarre2025wave}, we observe a power law close to $k_h^{-1.69}$ (panel (c)). For  $k_z/\kfz\gtrsim 1$, we rather observe a power-law close to $k_z^{-2}$ predicted by \cite{lanchon2023energy}. Note that, in this simulation with large-scale forcing, the spectrum at $k_h/\kfh\lesssim 1$ and $k_z/\kfz\lesssim 1$ may be affected by dissipation. \\

\begin{figure}
	\centering
	\includegraphics[width=\columnwidth]{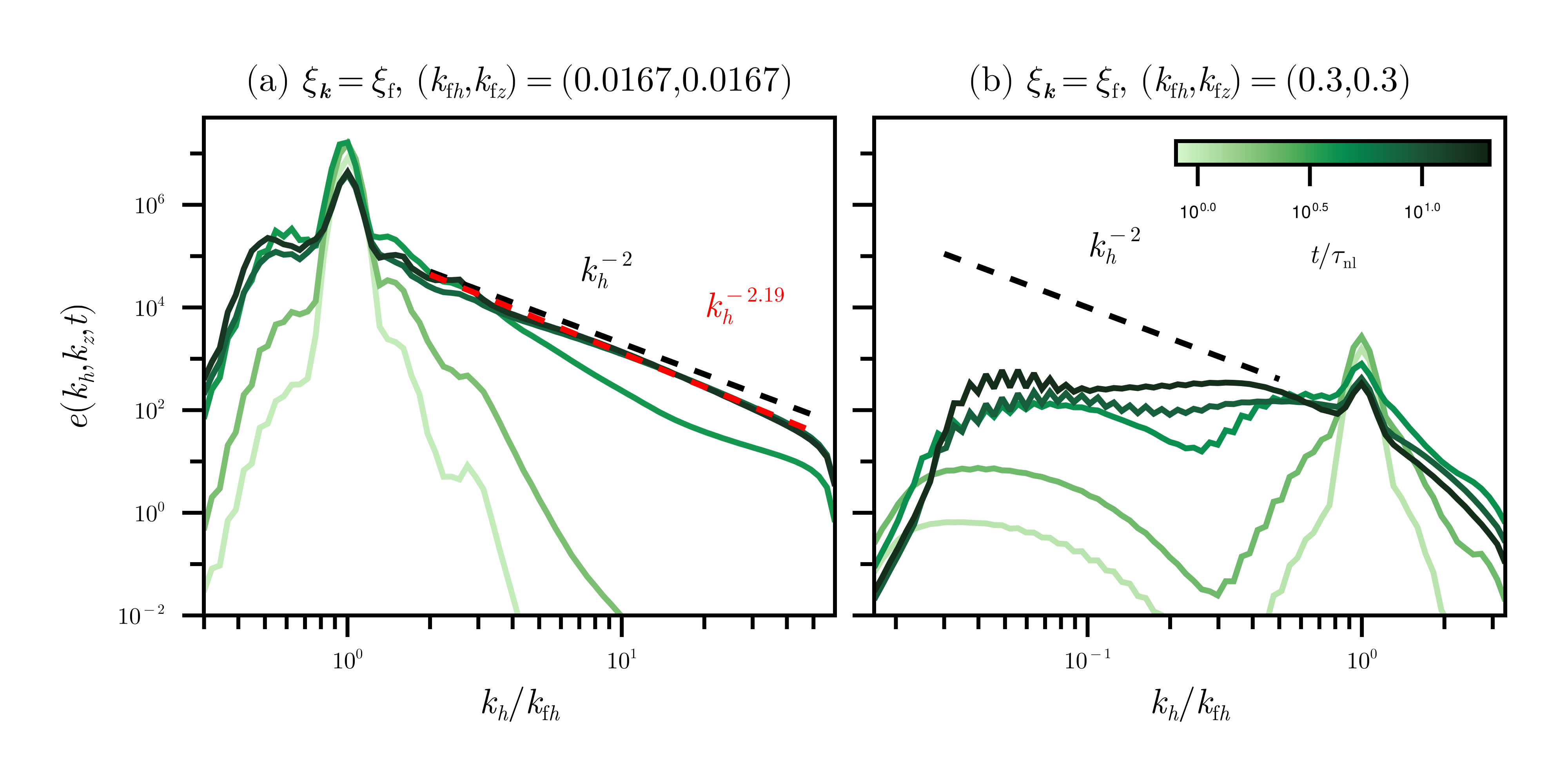}
	\caption{Energy spectrum on ID lines $\xik=\xif$ at different times: (a) $k \gtrsim \kf$ with large scale forcing and (b) $k \lesssim \kf$ with simulation small scale forcing with respect to the computational box. We show the theoretical predictions $\propto k_h^{-2}$ \cite{lanchon2023energy} and $\propto k_h^{-2.19}$ \cite{lvov2010oceanic} for reference.}\label{fig5}
\end{figure}

In FIG.\ref{fig5}, we show the ID slice $\xik=\xif$ of the energy spectrum at different times for simulations with large-scale forcing (panel (a)) and small-scale forcing (panel (b)). Employing two different simulations allows us to address the roles of IR-ID and UV-ID separately. For the large-scale forcing (panel (a)), we observe the energy injection at $k_h/\kfh\simeq1$ at early time, and then the development of a self-similar spectrum after a few non-linear times. Here, the energy transfer is towards small scales. The scaling law observed on the ID line is in good agreement with the ID theoretical prediction $e(k_h,k_z) = 4\pi k_h \ok \nk \propto k_h^{3/2} \xik^{1/2} \nk \propto \xik^{1/2} k_h^{-2}$ \cite{lanchon2023energy}, but in even better agreement with the scaling $\propto \xik^{1/2} k_h^{-2.19}$ \cite{lvov2010oceanic,dematteis2021downscale}. Yet, note that the spectrum may be influenced by other interactions for large times, which may explain why we retrieve the later prediction that accounts for all wave interactions. Also, there is little difference between the two spectral slopes. For the small-scale forcing (panel (b)), we observe that the spectrum's evolution is not self-similar, and the scaling law remains unclear. At later times, other interactions than ID start to play an important role. \\

\begin{figure}
	\centering
	\includegraphics[width=\columnwidth]{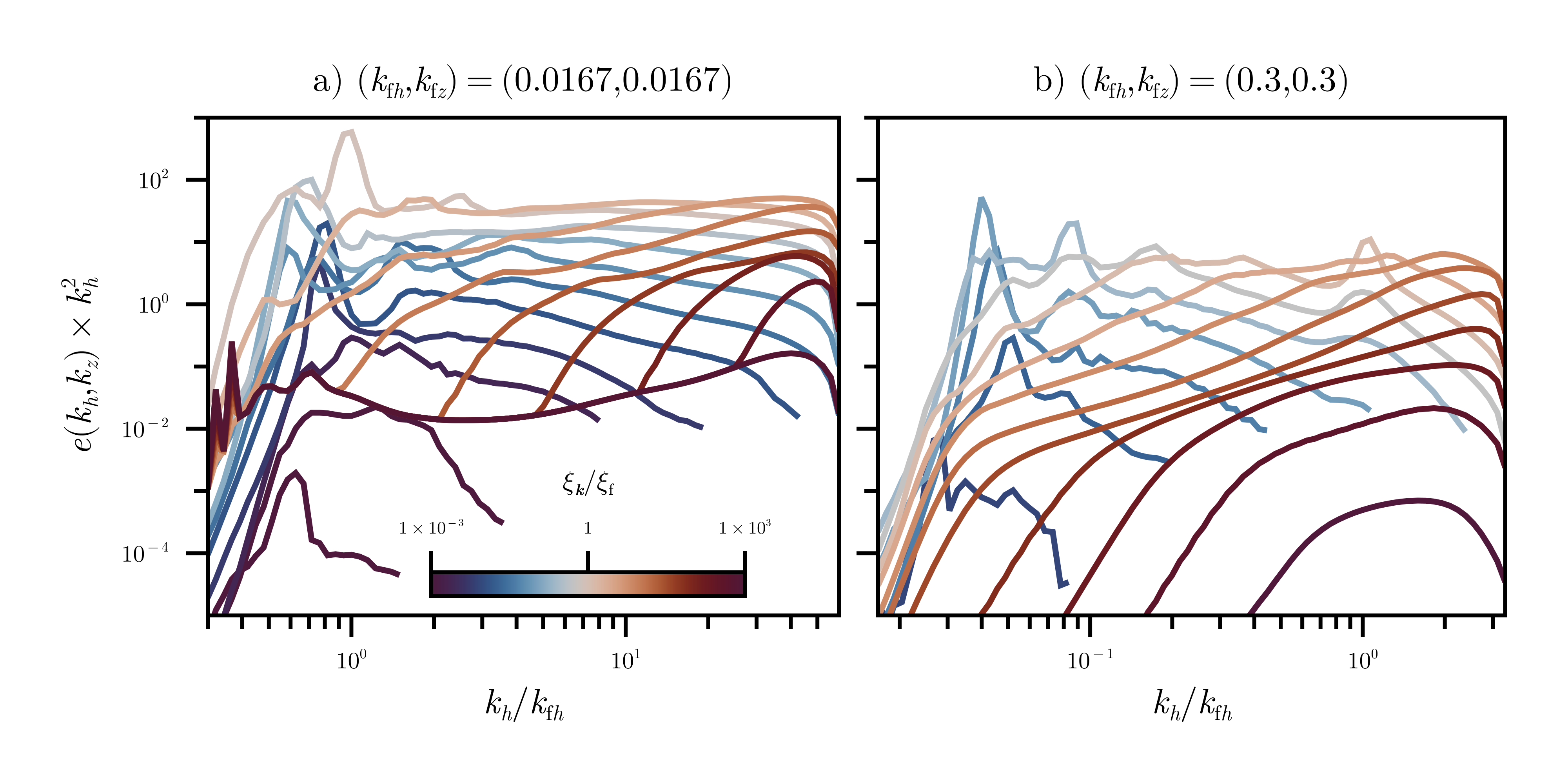}
	\caption{Energy spectrum at the end of the simulations as a function of $k_h$ for several ID lines $\xik/\xif =$ constants (i.e. $k_z = \sqrt{k_h/\xik}$). (a) Large scale forcing simulation and (b) small scale forcing simulation. We compensate the spectra by the ID theoretical prediction \cite{lanchon2023energy}, so a horizontal line corresponds to a good agreement with the theory.}\label{fig6}
\end{figure}

We saw in FIG.\ref{fig5}(a) that the ID prediction \cite{lanchon2023energy} agrees with the simulation employing a large-scale forcing on the ID line. A natural question is whether the UV-ID interaction imposes this scaling in the entire spectral space, or whether the interplay with other interactions leads to a different power law? To address this question, we show in FIG.\ref{fig6} the compensated energy spectrum for different values of $\xik/\xif$. For the large-scale forcing simulation (panel(a)), we observe different behaviors at small and large scales. When $\xik\simeq\xif$ (grey lines), the spectrum agrees well with the theoretical prediction, indicating that UV-ID is strong enough to impose the ID scaling \cite{lanchon2023energy} on waves interacting with the forcing. Also, we do not observe the scaling \eqref{eq:IDnewprediction}, derived by assuming a fixed spectrum at large scale and fixed cut-off. On the contrary, we observe deviation from the theoretical prediction when $\xik\lesssim\xif$ (blue lines) or $\xik\gtrsim\xif$ (red lines), with different tendencies. It shows the complexity of IGW turbulence and the necessity of accounting for other interactions for an accurate description. For the small-scale forcing simulation (panel(b)), we observe the same tendencies for $\xik\lesssim\xif$ (blue lines) and $\xik\gtrsim\xif$ (red lines). Yet, there is no good agreement with the ID theoretical prediction even when $\xik\simeq\xif$ (grey lines). It shows that UV-ID and IR-ID have qualitatively different effects on the wave's evolution. \\

\begin{figure}
	\centering
	\includegraphics[width=\columnwidth]{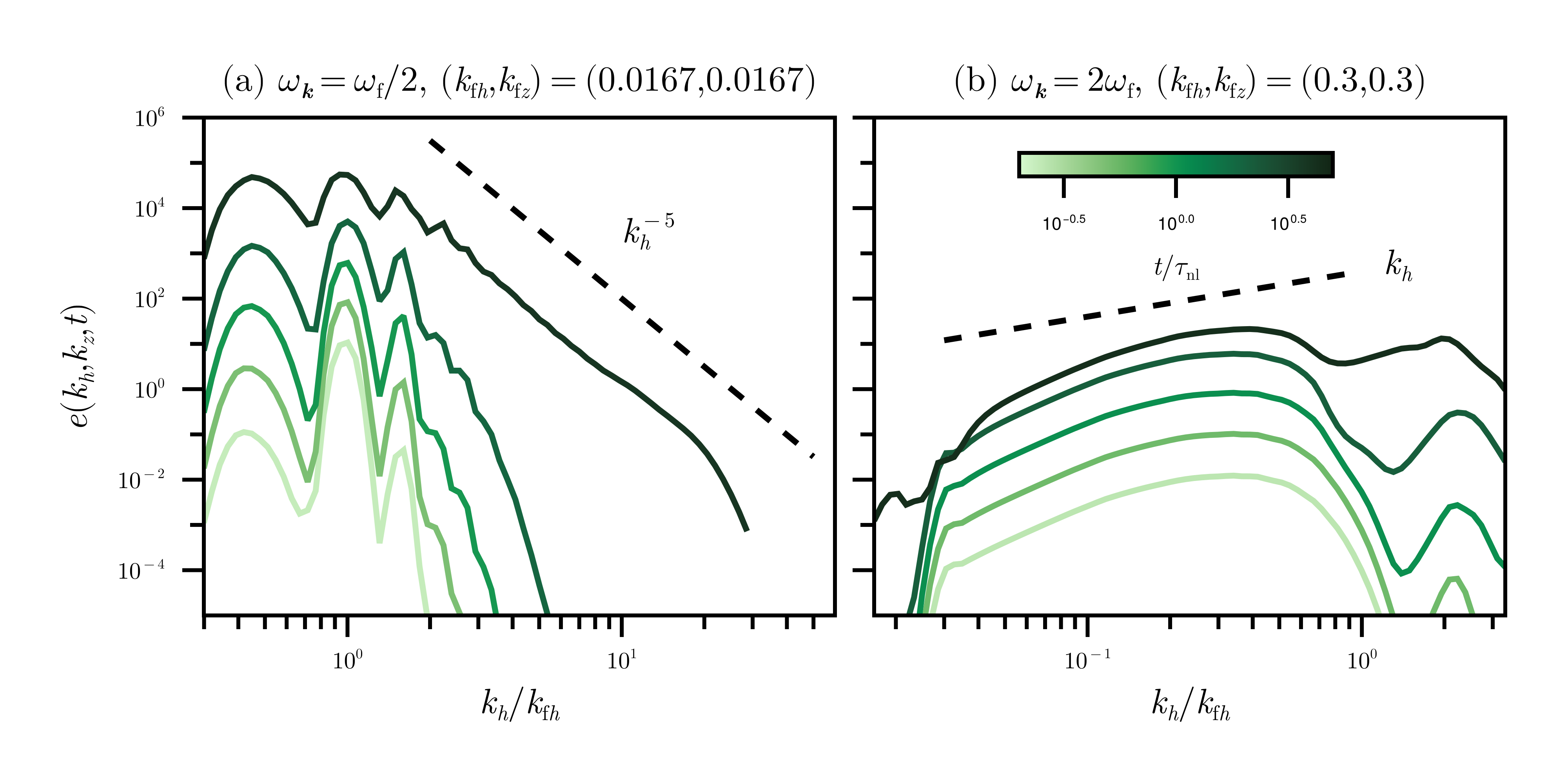}
	\caption{Energy spectrum on PSI lines at different times: (a) $\ok=\of/2$ with the large scale forcing simulation} and (b) $\ok=2\of$ with the small scale forcing simulation. We show some power laws for reference.\label{fig7}
\end{figure}

In FIG.\ref{fig7}, we show the PSI slices of the energy spectrum at different times for simulations with large-scale forcing (panel (a)) and small-scale forcing (panel (b)). Employing two different simulations allows us to better address the roles of IR-PSI and UV-PSI. For the large-scale forcing (panel (a)), we observe the energy injection at $k_h/\kfh\simeq1$ at early time, and then the development of a self-similar spectrum after a few non-linear times. Here, the energy transfer is towards small scales. After tens of nonlinear times, we observe a power law close to $k_h^{-5}$. Yet, the spectrum is not fully developed, and other interactions are important at later times, so it remains unclear if this scaling law corresponds to a steady power law of IGW under UV-PSI interactions. Unlike ID interactions \cite{mccomas1977resonant,lanchon2023energy}, we are not aware of any theoretical predictions or diffusion equation for PSI interactions only. For the small-scale forcing (panel (b)), we observe that a fast equilibration of the wave-action at large scale, with a scaling law close to $\nk \propto 1$ such that $e(k_h,k_z) = 4\pi k_h \ok \nk \propto k_h$ on the PSI line. As for ID, it shows that IR-PSI and UV-PSI have very different dynamical effects on IGW turbulence. \\

\subsection{Large and small frequency forcing: ES interaction \label{subsec:small-large-frequency}}

\begin{figure}
	\centering
	\includegraphics[width=\columnwidth]{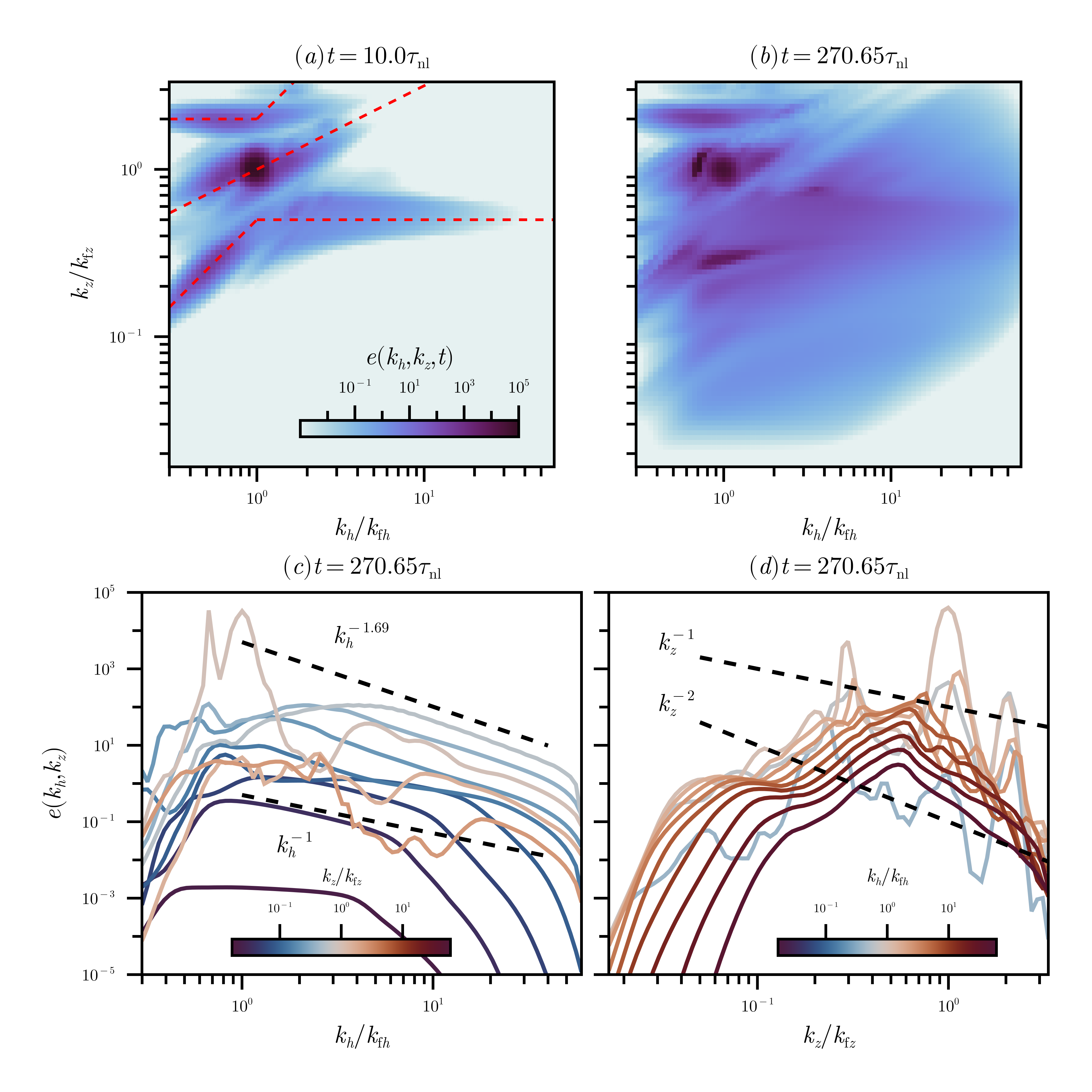}
	\caption{Energy spectrum $e(k_h,k_z,t)$ at two different times (a-b) and its slices at the last time (c-d) for the simulation with large frequency forcing with respect to the computational box. In panels (c-d), the dashed lines show the theoretical predictions $e(k_h,k_z) \propto k_h^{-1.69} k_z^{-1}$ \cite{lvov2010oceanic} and $e(k_h,k_z) \propto k_h^{-1} k_z^{-2}$ \cite{lanchon2023energy}.}\label{fig8}
\end{figure}

We show the energy spectrum of the simulation with small frequency forcing in FIG.\ref{fig8}(a-b). In this case, UV-PSI, IR-PSI, UV-ID, IR-ID, and IR-ES are inefficient since dissipation occurs at vertical scales smaller and horizontal scales larger than the forcing. The main interaction at play after a few nonlinear times is UV-ES, which transfers energy to small horizontal scales, i.e., large frequencies (panel (a)). It is consistent with \citet{wu2023energy}, who show that ES can transfer energy to large frequencies, even when rotation is added. Yet, this transfer is very slow, and this simulation did not reach a steady state even after hundreds of nonlinear times (panel (b)). At the end of the simulation, we do observe a power law close to $k_h^{-1.69}$ for many $k_z$ (panel (c)). The scaling in $k_z$ is less clear, with still different tendencies depending on whether $k_z/\kfz$ is small or large (panel (d)). \\

\begin{figure}
	\centering
	\includegraphics[width=\columnwidth]{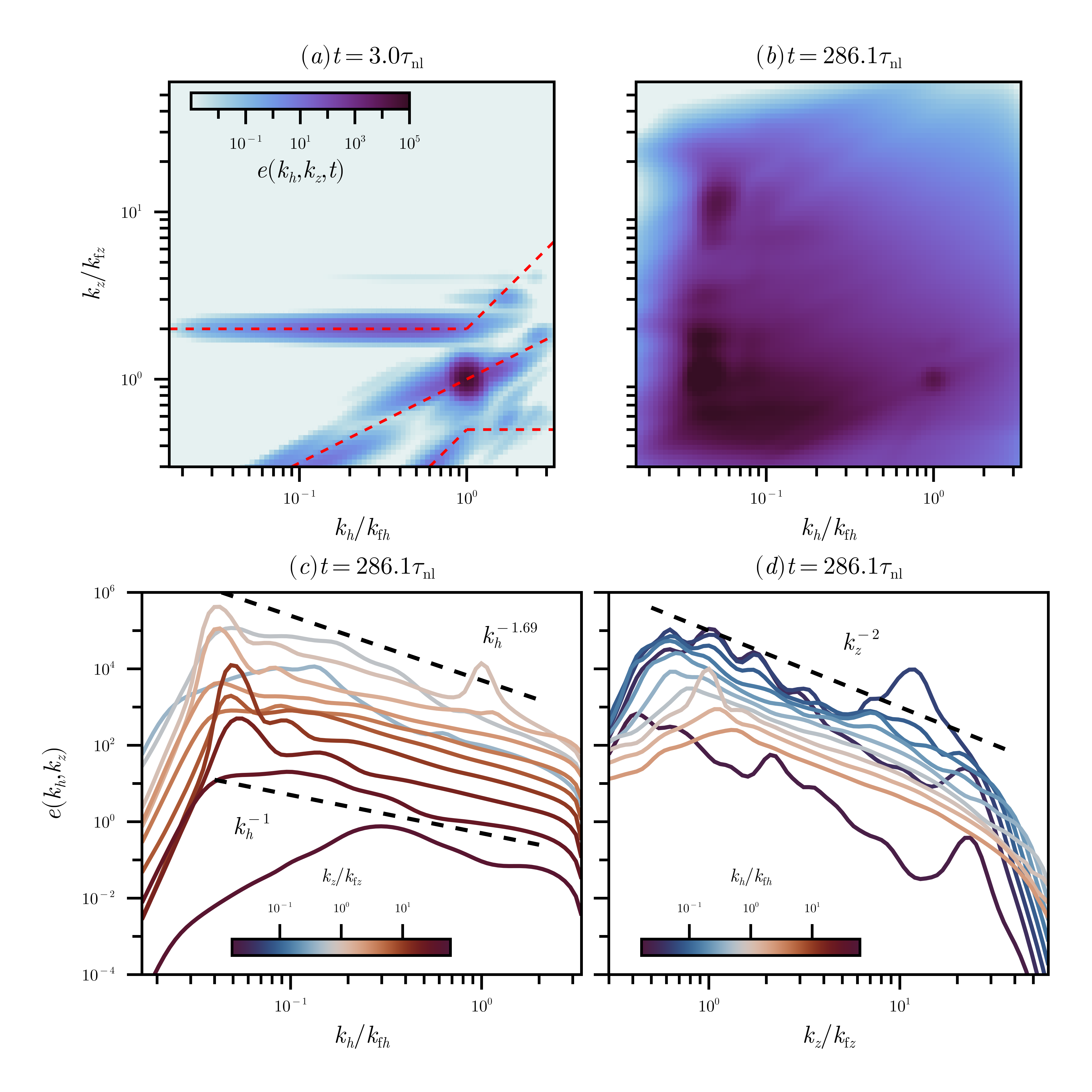}
	\caption{Energy spectrum $e(k_h,k_z,t)$ at two different times (a-b) and its slices at the last time (c-d) for the simulation with small frequency forcing with respect to the computational box. In panels (c-d), the dashed lines show the theoretical predictions $\propto k_h^{-1.69} k_z^{-1}$ \cite{lvov2010oceanic} and $\propto k_h^{-1} k_z^{-2}$ \cite{lanchon2023energy}.}\label{fig9}
\end{figure}

We show the energy spectrum of the simulation with large frequency forcing in FIG.\ref{fig9}. In this case, the main interaction at play after a few nonlinear times is IR-ES, which transfers energy to large horizontal scales, i.e., small frequency at constant $k_z$ (panel (a)). At the end of the simulation, after hundreds of nonlinear times, we obtain a well-developed spectrum (panel (b)), characterized by spectral peaks at small $k_h$ in the simulation with large-scale forcing (FIG.\ref{fig4}) and small-scale forcing \cite{labarre2025wave}. \\

\begin{figure}
	\centering
	\includegraphics[width=\columnwidth]{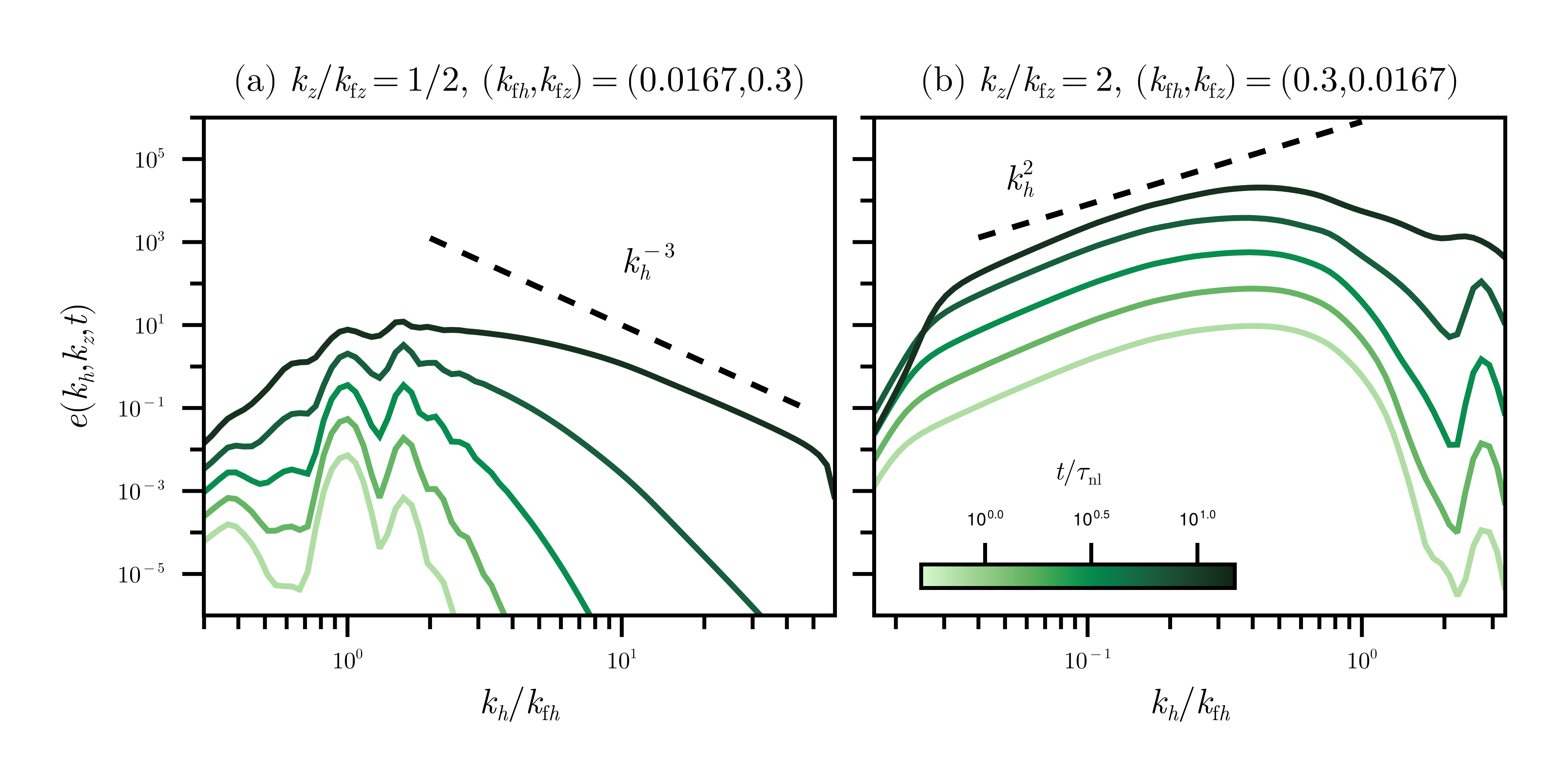}
	\caption{Energy spectrum on ES lines at different times: (a) $k_z=\kfz/2$ with the small frequency forcing simulation and (b) $k_z=2\kfz$ with the large frequency forcing simulation. We show some power laws for reference.} \label{fig10}
\end{figure}

In FIG.\ref{fig10}, we show the ES slices of the energy spectrum at different times for simulations with small frequency forcing (panel (a)) and large frequency forcing (panel (b)). Employing two different simulations allows us to address the roles of IR-ES and UV-ES separately. For the large-scale forcing (panel (a)), we observe the energy injection at $k_h/\kfh\simeq1$ at early time, and then the development of a self-similar spectrum after a few non-linear times. The energy transfer is towards small scales. As we saw in FIG.\ref{fig8}, the energy transfer of UV-ES is very slow. Only after about forty nonlinear times do we start to observe a power law close to $k_h^{-3}$. Yet, the spectrum is not fully developed, and other interactions are important at later times, so it remains unclear if this scaling law corresponds to a steady power law of IGW under UV-PSI interactions. Unlike ID interactions \cite{mccomas1977resonant,lanchon2023energy}, we are not aware of any theoretical predictions or diffusion equation for ES interactions. For the small-scale forcing (panel (b)), we observe that IR-ES results in a fast equilibration of the wave-action at large scale, with a scaling law close to $\nk \propto 1$ such that $e(k_h,k_z) = 4\pi k_h \ok \nk \propto k_h^2$ on the ES line. This behavior is similar to IR-PSI (FIG.\ref{fig7}(b)). As for ID and PSI, it shows that IR-ES and UV-ES have very different dynamical effects on IGW turbulence. \\

\subsection{Comparison to ID theoretical predictions \label{subsec:comparison-ID}}

In this subsection, we compare the two predictions derived from the ID diffusion equation, namely equations ~\eqref{eq:IDnewprediction} and \citet{lanchon2023energy}. It is important to note that the two predictions are not in contradiction, since they correspond to different signs of the spectral exponents, and then different directions of wave-action fluxes \eqref{eq:fluxdirection}. They are therefore not expected to shape the same region of the spectral space. \\

\begin{figure}
	\centering
	\includegraphics[width=\columnwidth]{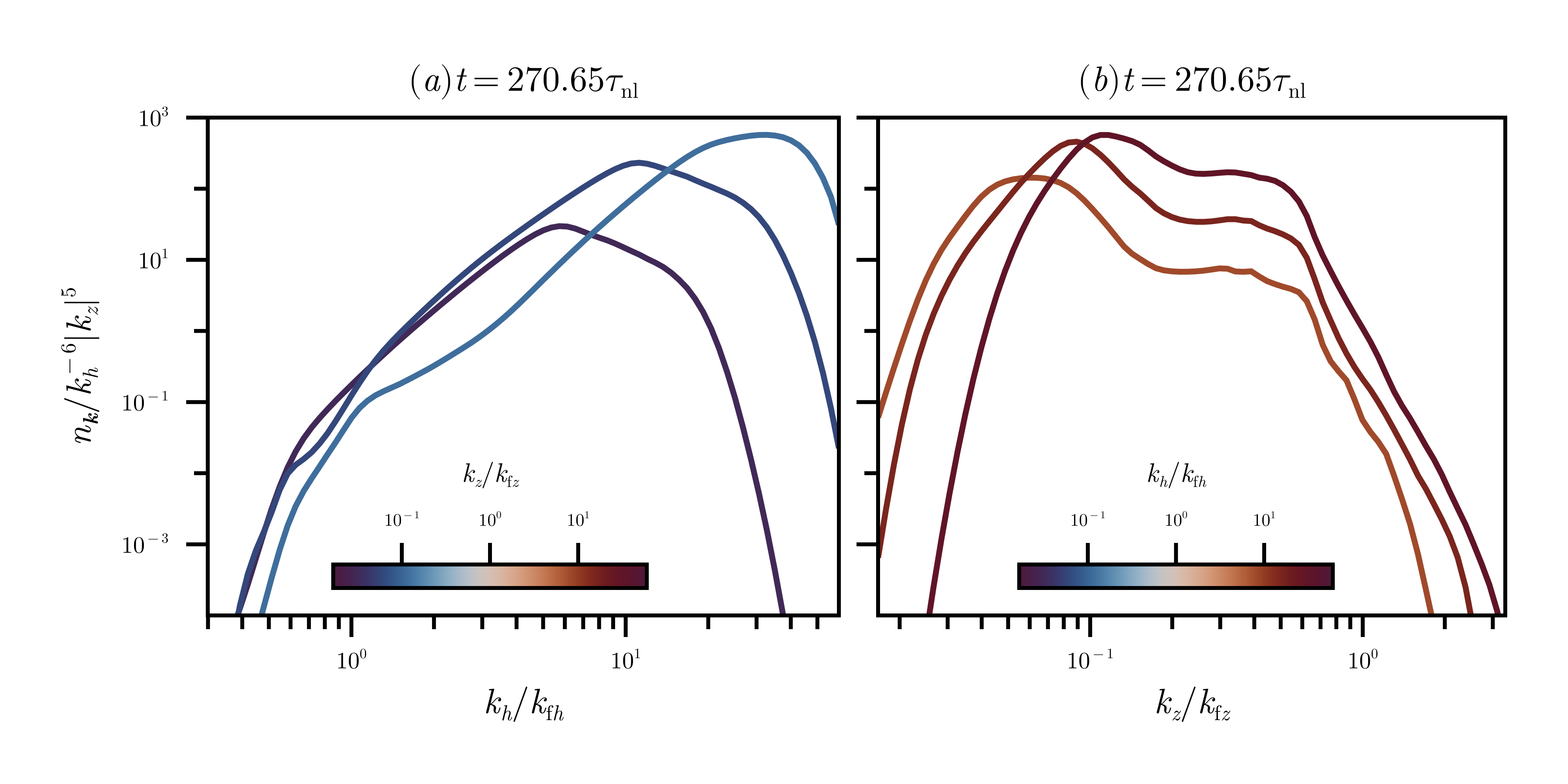}
	\caption{Slices of the 3D wave action spectrum at the end of the simulation with the small frequency forcing simulation, compensated by our theoretical prediction \eqref{eq:IDnewprediction}. We keep only slides in the inertial range with $k_h \gg \kfh$ and $k_z \ll \kfz$.} \label{fig11}
\end{figure}

Our theoretical prediction \eqref{eq:IDnewprediction} corresponds to a flux toward large $k_h$ and small $k_z$. To check this prediction, we use a simulation with small $k_h$ and large $k_z$ (i.e., small-frequency) forcing. In FIG.\ref{fig11}, we show the compensated wave action spectrum. In panel (a), we observe a short region for small $k_z$ (blue lines) where the scaling $\nk\propto k_h^{-6}$ may be appropriate. Yet, this region is too narrow to be conclusive. In panel (b), however, we see a better agreement with our prediction, with almost half a decade of $\nk\propto|k_z|^5$ for large $k_h$ (red lines).

\begin{figure}
	\centering
	\includegraphics[width=\columnwidth]{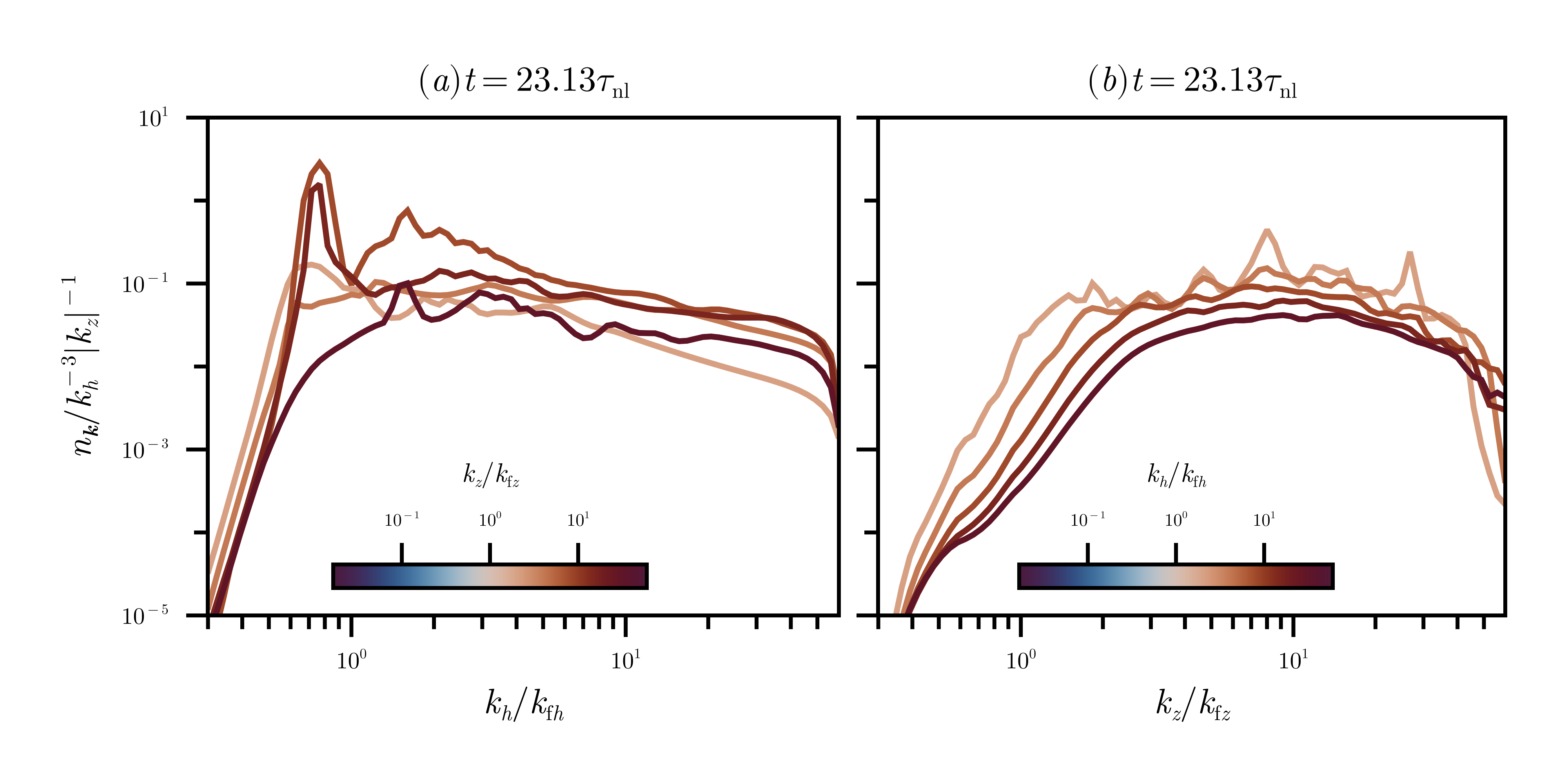}
	\caption{Slices of the 3D wave action spectrum at the end of the simulation with the large scale forcing simulation, compensated by the theoretical prediction of \citet{lanchon2023energy}. We keep only slides in the inertial range with $k_h \gg \kfh$ and $k_z \gg \kfz$.} \label{fig12}
\end{figure}

The \citet{lanchon2023energy} prediction favors large $k_h$ and large $k_z$, so we use a simulation with small $k_h$ and large $k_z$ (i.e., small-frequency) forcing. In FIG.\ref{fig12}, we show the compensated wave action spectrum. We observe that both the $k_h$ (a) and the $k_z$ (b) predictions fit reasonably well for sufficiently large $k_h$ and $k_z$. Yet, the $k_h$-lograrithmic slope is slightly steeper than $-3$. 

\section{Conclusions \label{sec:Conclusions}}

We have investigated the evolution of IGW turbulence in the hydrostatic limit by using WKE simulations. Consistent with earlier studies, the evolution results mostly from nonlocal interactions, even if the local interactions play a non-negligible role in smoothing the spectrum. Varying the position of the forcing, we have observed the effects of the six nonlocal interactions (UV-ID, IR-ID, UV-PSI, IR-PSI, UV-ES, and IR-ES) on the wave spectrum evolution. \\

Using the diffusion equation derived by \cite{mccomas1977resonant,lanchon2023energy} for (UV)-ID interactions, we have found a new bi-homogeneous steady solution for this non-local interaction (\ref{eq:IDnewprediction}). This prediction is for a wave action transfer toward large $k_h$ and small $k_z$, and it is in partial agreement with our simulation with small frequency forcing. The other ID prediction obtained by \cite{lanchon2023energy} corresponds to a wave action transfer toward large $k_h$ and large $k_z$, and it is in relatively good agreement with our simulation with large scale forcing. \\
 
The other transfers to small scale, resulting from UV-PSI and UV-ES, are slower than UV-ID, so they are more difficult to investigate. Yet they play an important role in the dynamical evolution of IGW, as noted earlier \cite{olbers2020psi,wu2023energy}. The transfers to large scale due to IR-PSI and IR-ES are very similar and seem to lead to an equilibration of the 3D wave action on the lines $\ok=2\of$ and $k_z=2\kfz$ respectively. Overall, our study shows that a purely bihomogeneous spectrum is unlikely to represent the steady state of IGW turbulence. Indeed, our simulations present different spectral slopes depending on the sector we consider in spectral space relative to the forcing. Yet, a power law close to $e(k_h,k_z) \propto f(k_z) k_h^{-1.69}$ \cite{lvov2010oceanic, dematteis2021downscale} is in reasonable agreement with our simulations over a large range of scales. Therefore, finding steady spectra that go beyond bihomogeneous scaling and account for all IGW interactions is important for future studies. \\

\textbf{Supplementary material}: We provide movies of the 2D energy spectra and netCDF files containing the outputs for all the WKE simulations on this repository : \href{https://doi.org/10.57745/MW3H7Q}{https://doi.org/10.57745/MW3H7Q}.

\begin{acknowledgments}
Computations have been done on the ``Mesocentre SIGAMM'' machine, hosted by Observatoire de la Cote d'Azur. This work was supported by the Simons Foundation project ``Collaboration in Wave Turbulence'' (award ID 651471). We thank Nicolas Lanchon, Pierre-Philippe Cortet, Yue Wu, Yulin Pan, Giovanni Dematteis, Nicolas Mordant and Claude Cambon for fruitful discussions.
\end{acknowledgments}

\appendix

\section{Derivation of the ID equation \label{appendix}}

We use the fact that, by definition, (UV)-ID triads satisfy the following properties: $|\kk_2| \ll |\kk_1| \sim |\kk|$ and $\omega_2 \ll \omega_1 \sim \ok$. It follows that we also have $|k_{2z}| \ll |k_{1z}|, |k_z|$ and $k_{2h} \ll k_{1h}, k_{h}$. For more, we consider horizontally isotropic spectra, with energy concentrated at large scales so $n_2 \gg n_1, \nk$. It follows that there is no resonance $\kk_2=\kk_1+\kk$ so the the WKE \eqref{eq:WKE} becomes 
\begin{align}
    \dot{n}_{\kk} &= \int ~ \left[ f_{\kk-\kk_2,\kk_2}^{\kk} - f_{\kk,\kk_2}^{\kk+\kk_2}  \right] ~ \diff \kk_2 \\
    &\simeq \int ~ \left[ - \kk_2 \cdot \left. \bnabla_{\kk'} f_{\kk',\kk_2}^{\kk} \right|_{\kk'=\kk} - \kk_2 \cdot \left. \bnabla_{\kk'} f_{\kk,\kk_2}^{\kk'} \right|_{\kk'=\kk} \right] ~ \diff \kk_2 \\
    &= - \int ~ \kk_2 \cdot \bnabla_{\kk} f_{\kk,\kk_2}^{\kk} ~ \diff \kk_2 \\
\end{align}
where
\begin{align}
    f_{\kk_1,\kk_2}^{\kk} &= 4\pi \left|\Votk\right|^2 n_2 \left(n_1-\nk\right) ~ \delta\left(\ok-\oo-\ot\right) \\
    &\simeq - 4\pi \left|\Votk\right|^2 n_2 \left( \kk_2 \cdot \bnabla_{\kk} \nk \right) ~ \delta\left(\kk_2 \cdot \bnabla_{\kk} \ok - \ot \right) \\
    &= - \frac{4\pi}{N} \left|\Votk\right|^2 n_2 \left( \kk_2 \cdot \bnabla_{\kk} \nk \right) ~ \delta\left( -\frac{k_h k_{2z} }{k_z|k_z|} - \frac{k_{2h}}{|k_{2z}|} \right) \\
    &= - \frac{4\pi}{N} \left|\Votk\right|^2 n_2 \left( \kk_2 \cdot \bnabla_{\kk} \nk \right) ~ \delta\left( k_{2z} \left[ \sign(k_{2z}) \frac{k_{2h}}{k_{2z}^2} + \sign(k_z) \frac{k_h}{k_z^2} \right] \right) \\
   &= - \frac{4\pi}{N} \left|\Votk\right|^2 n_2 \left( \kk_2 \cdot \bnabla_{\kk} \nk \right) ~ \delta\left( k_{2z} \left[ \frac{k_{2h}}{k_{2z}^2} - \frac{k_h}{k_z^2} \right] \right).
\end{align}
In the last equation, we have used the fact that $\sign(k_{2z})=-\sign(k_z)$ for having resonance. \\

Combining the two previous expressions, we can write the WKE as a diffusion equation
\begin{align}
    \derp{n}{t} &\simeq \derp{}{k_i} \left( D_{ij}(\kk) \derp{n}{k_j} \right) \\
    D_{ij}(\kk) &= \frac{4\pi}{N} \int ~ k_{2i} k_{2j} n_2 |V_{\kk \kk 2}|^2 ~ \delta\left( k_{2z} \left[ \frac{k_{2h}}{k_{2z}^2} - \frac{k_h}{k_z^2} \right] \right) ~ \diff^3 \kk_2
\end{align}
where the indices $i$ and $j$ are for Cartesian coordinates $(x,y,z)$, and we use summation over repeated indices. We simplify the interaction coefficient as follows
\begin{equation}
    |V_{\kk \kk 2}|^2 = \frac{k_h^2 k_{2h}}{32} \left(\sqrt{\left|\frac{k_{2z}}{k_z^2}\right|} + 2 \frac{\kk_h \cdot \kk_{2h}}{k_h k_{2h}} \sqrt{\left|\frac{1}{k_{2z}}\right|} \right)^2 \simeq \frac{k_h^2 k_{2h}}{8|k_{2z}|} \cos^2(\phi_{\kk} - \phi_2)
\end{equation}
where $\phik$ is the azimuthal angle such that $\kk = (k_x,k_y,k_z) = (k_h\cos\phik,k_h\sin\phik,k_z)$. Using the last relation in the diffusion coefficient and using cylindrical coordinates to integrate, one obtains
\begin{align}
    D_{ij}(\kk) &\simeq \frac{\pi}{2N} \int ~ k_{2i} k_{2j} n_2 \frac{k_h^2 k_{2h}^2}{|k_{2z}|} \cos^2(\phi_{\kk} - \phi_2) ~ \delta\left( k_{2z} \left[ \frac{k_{2h}}{k_{2z}^2} - \frac{k_h}{k_z^2} \right] \right) ~ \diff \phi_2 \diff k_{2h} \diff k_{2z}.
\end{align}
If we assume that the wave-action spectrum is horizontally isotropic, i.e., independent of $\phik$, one can write the diffusion equation in cylindrical coordinates given in equations (\ref{eq:DiffusionEquation}-\ref{eq:DiffusionEquationEnd}) (see the supplemental material of \cite{lanchon2023energy} for details).

\bibliography{biblio}

\end{document}